\documentclass[
 reprint,
 amsmath,
 amssymb,
 aps,
 prresearch,
 superscriptaddress,
 nofootinbib,
]{revtex4-2}
\usepackage[utf8]{inputenc}
\usepackage[T1]{fontenc}
\usepackage{graphicx}
\usepackage{adjustbox}
\usepackage{subcaption}

\DeclareUnicodeCharacter{2194}{\ensuremath{\leftrightarrow}}
\DeclareUnicodeCharacter{2212}{\ensuremath{-}}
\DeclareCaptionJustification{fulljust}{\leftskip=0pt \rightskip=0pt \parfillskip=0pt plus 1fil\relax}
\usepackage{xcolor}
\usepackage{placeins}
\usepackage{siunitx}
\usepackage{braket}
\usepackage{gensymb}
\usepackage{textcomp}
\usepackage{float}
\usepackage[version=4]{mhchem}
\usepackage{booktabs}
\usepackage{setspace}
\usepackage[english]{datetime2}
\usepackage{hyperref}

\newcommand{\reportednumber}[1]{\textcolor{black}{#1}}

\DeclareSIUnit\ppm{ppm}

\newcommand{\EuropiumThreePlus}[0]{$\mathrm{Eu^{3+}}$}
\newcommand{\EuropiumOneFiveThree}[0]{$\mathrm{^{153}Eu}$}
\newcommand{\EuropiumOneFiveOne}[0]{$\mathrm{^{151}Eu}$}
\newcommand{\EuropiumOneFiveThreeThreePlus}[0]{$\mathrm{^{153}Eu^{3+}}$}
\newcommand{\Anhydrite}[0]{$ \mathrm{CaSO_4}$}
\newcommand{\SulfuricAcid}[0]{$ \mathrm{H_2SO_4}$}
\newcommand{\SevenFJtoFiveDZeroTransition}[1]{$^{7}\mathrm{F}_{#1}{\leftrightarrow}{}^{5}\mathrm{D}_{0}$}
\newcommand{\FiveDZero}[0]{$\mathrm{^5D_0}$}
\newcommand{\SevenFZero}[0]{$\mathrm{^7F_0}$}
\newcommand{\CalciumTwoPlus}[0]{$\mathrm{Ca^{2+}}$}
\newcommand{\YSO}[0]{$ \mathrm{Y_2SiO_5}$}
\newcommand{\InhomogeneousLinewidth}[0]{$\Gamma_\mathrm{ih}$}
\newcommand{\ELab}[0]{\vec{\mathcal{E}}}

\newcommand{\HoleBurnTime}[0]{\reportednumber{\qty{10}{\second}}}
\newcommand{\HoleBurnPower}[0]{\reportednumber{\qty{800}{\micro\watt}}}
\newcommand{\HoleBurnScanRate}[0]{\reportednumber{\qty{50}{\kilo\hertz\per\milli\second}}}
\newcommand{\HoleBurnScanPower}[0]{\reportednumber{\qty{8}{\micro\watt}}}

\newcommand{\WNSMRatio}[0]{\reportednumber{\num{2.5(5)}}}

\newcommand{\SevenFZerotoFiveDZeroSpectroscopyTemperature}[0]{\reportednumber{\qty{4.3}{\kelvin}}}

\newcommand{\SiteACenter}[0]{\reportednumber{\qty{517774.26(5)}{\giga\hertz}}}
\newcommand{\SiteACenterNoUnit}[0]{\reportednumber{\num{517774.26(5)}}}
\newcommand{\SiteAWidth}[0]{\reportednumber{\qty{3.23(9)}{\giga\hertz}}}
\newcommand{\SiteAWidthNoUnit}[0]{\reportednumber{\num{3.23(9)}}}
\newcommand{\SiteAIntensity}[0]{\reportednumber{\num{0.341(19)}}}
\newcommand{\SiteALifetime}[0]{\reportednumber{\qty{2.07(8)}{\milli\second}}}
\newcommand{\SiteALifetimeNoUnit}[0]{\reportednumber{\num{2.07(8)}}}

\newcommand{\SiteBCenterNoUnit}[0]{\reportednumber{\num{517742.99(5)}}}

\newcommand{\SiteBWidthNoUnit}[0]{\reportednumber{\num{2.94(3)}}}
\newcommand{\SiteBIntensity}[0]{\reportednumber{\num{1}}}

\newcommand{\SiteBLifetimeNoUnit}[0]{\reportednumber{\num{2.13(6)}}}

\newcommand{\SiteCCenterNoUnit}[0]{\reportednumber{\num{517538.95(5)}}}

\newcommand{\SiteCWidthNoUnit}[0]{\reportednumber{\num{2.48(11)}}}
\newcommand{\SiteCIntensity}[0]{\reportednumber{\num{0.177(17)}}}

\newcommand{\SiteCLifetimeNoUnit}[0]{\reportednumber{\num{2.21(11)}}}

\newcommand{\SiteDCenterNoUnit}[0]{\reportednumber{\num{517793.08(5)}}}

\newcommand{\SiteDWidthNoUnit}[0]{\reportednumber{\num{2.78(7)}}}
\newcommand{\SiteDIntensity}[0]{\reportednumber{\num{0.346(18)}}}

\newcommand{\SiteDLifetimeNoUnit}[0]{\reportednumber{\num{2.13(8)}}}

\newcommand{\SiteAP}[0]{\reportednumber{\qty{7.41(2)}{\mega\hertz}}}
\newcommand{\SiteAEta}[0]{\reportednumber{\num{0.09(7)}}}
\newcommand{\AntiholeOneDetuning}[0]{\reportednumber{\qty{29.61(14)}{\mega\hertz}}}
\newcommand{\AntiholeTwoDetuning}[0]{\reportednumber{\qty{44.55(11)}{\mega\hertz}}}
\newcommand{\SiteAHoleLifetime}[0]{\reportednumber{\qty{8.6(4)}{\hour}}}

\newcommand{\SiteAHoleWidth}[0]{\reportednumber{\qty{1.86(6)}{\mega\hertz}}}

\newcommand{\AlignmentUncertainty}[0]{\reportednumber{\qty{0.5}{\degree}}}
\newcommand{\aAxisStarkSplittingConstant}[0]{\reportednumber{\qty{5.69(6)}{\kilo\hertz\per(\volt\per\centi\meter)}}}
\newcommand{\cAxisStarkSplittingConstant}[0]{\reportednumber{\qty{8.23(12)}{\kilo\hertz\per(\volt\per\centi\meter)}}}
\newcommand{\DAngleFromCAxis}[0]{\reportednumber{\qty{34.7(5)}{\degree}}}
\newcommand{\DAngleSigma}[0]{\reportednumber{\num{0.8}}}
\newcommand{\ElectrostaticEFieldAngle}[0]{\reportednumber{\qty{35.03}{\degree}}}
\newcommand{\cAxisSplitHoleField}[0]{\reportednumber{\qty{1580(20)}{\volt\per\centi\meter}}}
\newcommand{\cAxisSplitHoleSplitting}[0]{\reportednumber{\qty{27.8(3)}{\mega\hertz}}}

\newcommand{\DanbyOffset}[0]{\reportednumber{\qtyrange{180}{190}{\giga\hertz}}}
\newcommand{\DanbyAccuracy}[0]{\reportednumber{\qty{90}{\giga\hertz}}}

\newcommand{\SiteDDetuning}[0]{\reportednumber{\qty{18.81(7)}{\giga\hertz}}}

\newcommand{\ICPDopingFraction}[0]{\reportednumber{\qty{276(12)}{\ppm}}}

\newcommand{\UCSB}[0]{Department of Physics, University of California, Santa Barbara, Santa Barbara CA 93106, USA}
\newcommand{\UofT}[0]{Department of Physics, University of Toronto, Toronto ON M5S 1A7, Canada}
\newcommand{\UCSBMaterials}[0]{Materials Department, University of California, Santa Barbara, Santa Barbara CA 93106, USA}

\begin{document}
\preprint{APS/123-QED}

\date{\today}
\title{Spectroscopy of \EuropiumOneFiveThree\ in a low magnetic noise crystal}

\author{Fletch I. Hoppe}
\email[]{fletchhoppe@ucsb.edu}
\affiliation{\UCSB}

\author{Simon Poon}
\affiliation{\UCSB}

\author{Niketh Keshavan}
\affiliation{\UCSB}

\author{Varun Gala}
\affiliation{\UCSB}

\author{Samuel Salters}
\affiliation{\UCSBMaterials}

\author{Stephen D. Wilson}
\affiliation{\UCSBMaterials}

\author{Amar C. Vutha}
\affiliation{\UofT}

\author{Andrew M. Jayich}
\affiliation{\UCSB}

\begin{abstract}
    We report the synthesis of bulk, europium-doped \Anhydrite\ and the characterization of the electronic and hyperfine structure of the dopant \EuropiumThreePlus\ ion.  The low nuclear spin density of \Anhydrite\ is promising for long coherence times for spin impurities such as \EuropiumThreePlus.  We observed four \SevenFJtoFiveDZeroTransition{0}\ lines for the four non-equivalent \EuropiumThreePlus\ sites:  Site A had a center frequency of \SiteACenter, an inhomogeneous linewidth of \SiteAWidth, and a \FiveDZero\ state lifetime of \SiteALifetime.  We used spectral hole burning to measure a nuclear spin $T_1$ of \SiteAHoleLifetime\ at \SevenFZerotoFiveDZeroSpectroscopyTemperature, a ground-state hyperfine constant of \SiteAP, and an electric field gradient asymmetry parameter of \SiteAEta\ for \EuropiumOneFiveThreeThreePlus\ ions.  We measured the \SevenFJtoFiveDZeroTransition{0} linear Stark shift coefficients to be \aAxisStarkSplittingConstant\ and \cAxisStarkSplittingConstant\ for the crystal's $a$- and $c$-axes, respectively.
\end{abstract}

\maketitle

\section{Introduction}

Optically addressable spin impurities in solids are of interest for quantum memories \cite{Awschalom2018}, and recently impurities such as \EuropiumOneFiveThree\ and $\mathrm{^{167}Er}$ have been explored as probes of fundamental physics \cite{Sushkov2023, Ramachandran2023, Fan2026, Nima2025, Radak2026}.  Following these developments, an upper limit of \qty{1.2e-8}{\elementarycharge\femto\meter\cubed} was placed on the time-reversal-symmetry-violating nuclear Schiff moment of \EuropiumOneFiveThree\ using \EuropiumThreePlus:\YSO, probing new physics at the \qty{10}{\tera\electronvolt} energy scale \cite{Nima2026}.  The long coherence times of nuclear-spin impurities are advantageous for both quantum memories and fundamental physics probes and are typically limited by noise associated with nuclear spins in the host lattice \cite{Chirolli2008}.  Because this noise is magnetic, coherence times may be extended beyond \qty{10}{\hour} through dynamic decoupling at a zero first-order Zeeman (ZEFOZ) point \cite{Wang2025}.  However, both ZEFOZ and dynamic decoupling remove sensitivity to new physics for diamagnetic impurities \cite{Radak2026, Nima2026a}.  Decoherence can still be mitigated through lattice nuclear spin scrambling \cite{Nima2026a}.  A complementary route to extend coherence times is to use a host crystal with a low nuclear spin density \cite{Kanai2022, Zhang2024}.  Additional key criteria for host materials of optically addressable spin impurities include a large band gap and scalable growth \cite{Weber2010} as well as controllable doping and chemical stability.

Anhydrite (\Anhydrite) is promising for its low nuclear spin density, large band gap, and demonstrated growth.  Ca, S and O are dominated by spin zero isotopes (>99\% abundance).  Bulk, optical-grade, millimeter-scale crystals have been grown with flux \cite{Arkhangelskaya1958, Spurny1965, Wilke1968, Caprez1997} and solution methods \cite{Danby1982}.  Its \qty{9.6}{\electronvolt} band gap \cite{Kudryavtseva2014} promises transparency into the ultraviolet.  Despite the existence of hydrated \Anhydrite$\cdot$n($\mathrm{H_2O}$) phases, \Anhydrite\ powder is negligibly hygroscopic \cite{Chang1998, Ma2013}, and water uptake is practically non-existent in bulk crystals due to their significantly lower surface-area-to-volume ratios.  Other potential hosts that could exhibit long coherence times with enrichment include $\mathrm{BaZrO_3}$ \cite{Gupta2022}, $\mathrm{CaTiSiO_5}$ \cite{Capobianco1986}, $\mathrm{CaWO_4}$ \cite{An2025}, and the Mg \cite{Tanwar2022}, Sr \cite{Gupta2015}, and Ba \cite{Pires1997} orthosilicates.

Previous work on \EuropiumThreePlus:\Anhydrite\ demonstrated growth and optical spectroscopy of doped single crystals \cite{Danby1984}, spectral hole burning, and nuclear magnetic resonance (NMR) \cite{Silversmith1984,Silversmith1985}.  Applying these techniques to \EuropiumOneFiveThree\ is of particular interest, as the Schiff moment of \EuropiumOneFiveThree\ is significantly enhanced due to its octupolar nature \cite{Nima2026}, making it promising for measuring time-reversal symmetry ($T$) violation \cite{Flambaum2020b} and for searching for wavelike dark matter \cite{Flambaum2019a, Fan2026}.  Here we present the growth of bulk single crystals of \EuropiumThreePlus:\Anhydrite\ and measurements of the \SevenFJtoFiveDZeroTransition{0} line centers, linewidths, and linear Stark shift coefficients and of the \FiveDZero\ lifetimes.  We also demonstrate optical pumping into a nuclear spin state and measurements of the nuclear spin lifetime, the \EuropiumOneFiveThreeThreePlus\ quadrupole coupling and the electric field gradient asymmetry parameter.

\section{Crystal Growth}
To grow \EuropiumThreePlus:\Anhydrite\ crystals, we dissolved calcium nitrate tetrahydrate in sulfuric acid (\SulfuricAcid) and introduced europium as an oxide ($\mathrm{Eu_2O_3}$) in a \qty{1000}{\ppm} molar ratio with calcium \cite{Danby1984}.  The sulfuric acid solution was slowly evaporated at \qty{240}{\celsius}, well below sulfuric acid's boiling point of \qty{337}{\celsius} \cite{Apodaca2017}, by flowing nitrogen over the solution at a rate of \qty{0.25}{\liter\per\min}.  After the solution reached saturation, \EuropiumThreePlus:\Anhydrite\ precipitated over roughly two weeks.  The \SulfuricAcid\ carried by the nitrogen was neutralized by passing the gas through sodium hydroxide base washes before venting.

\Anhydrite\ has retrograde solubility in \SulfuricAcid\ \cite{Azimi2007}, so decreasing the temperature at the meniscus suppressed nucleation on the walls of the flask and encouraged nucleation at the flask's bottom.  We achieved this temperature gradient by using a \qty{250}{\milli\liter} flask in a \qty{500}{\milli\liter}-capacity heating mantle, leaving only the flask's base directly heated.

\begin{figure}
    \centering
    \includegraphics[width=1\linewidth]{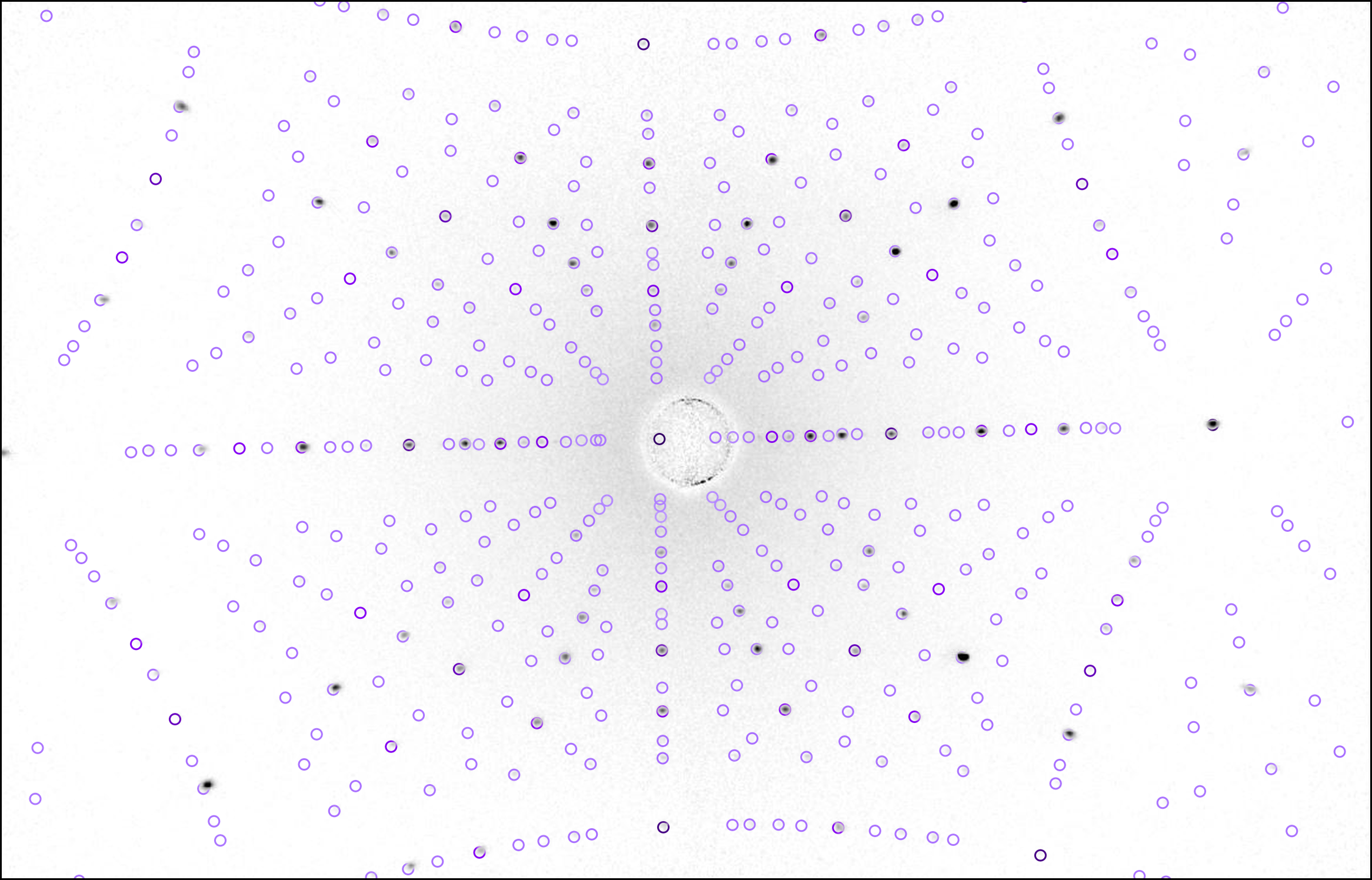}
    \caption{
        Laue pattern of a \EuropiumThreePlus:\Anhydrite\ crystal.  Collimated X-rays are incident on the crystal and coherently reflected off the crystal planes, forming the dark spots.  The central artifact is the blind spot produced by the X-ray collimator blocking the detector.  The clarity of the pattern indicates a single bulk crystal.  We oriented the sample through comparison of this pattern with a simulation (purple circles) \cite{Hawthorne1975}.  The weights of the purple circles correspond to the predicted scattering intensities for each face.  Here, the X-ray beam was normal to a macroscopic crystal face identified as the crystal $ac$-plane.
    }
    \label{fig:xrd}
\end{figure}

We ran the growth procedure multiple times, and the largest, clearest crystals were rinsed with water and annealed at \qty{400}{\celsius} for \qty{4}{\hour} to confirm the absence of interstitial water and remove residual acid.  Inductively coupled plasma optical emission spectrometry indicated a \ICPDopingFraction\ Eu:Ca molar ratio.  \Anhydrite\ preferentially cleaves and grows along faces normal to the crystal cell axes \cite{Chang1998}.  We oriented samples relative to those faces using Laue diffraction, see Fig.~\ref{fig:xrd}.  The largest crystal grown was \qtylist[list-final-separator = {, and }]{3.88; 2.58; 4.93}{\milli\meter} along the crystal $a$-, $b$-, and $c$-axes, respectively, in the $Amma$ axis convention of Hawthorne and Ferguson \cite{Hawthorne1975}.

\section{\SevenFJtoFiveDZeroTransition{0} spectroscopy}
\begin{figure}
    \centering
    \includegraphics[width=1\linewidth]{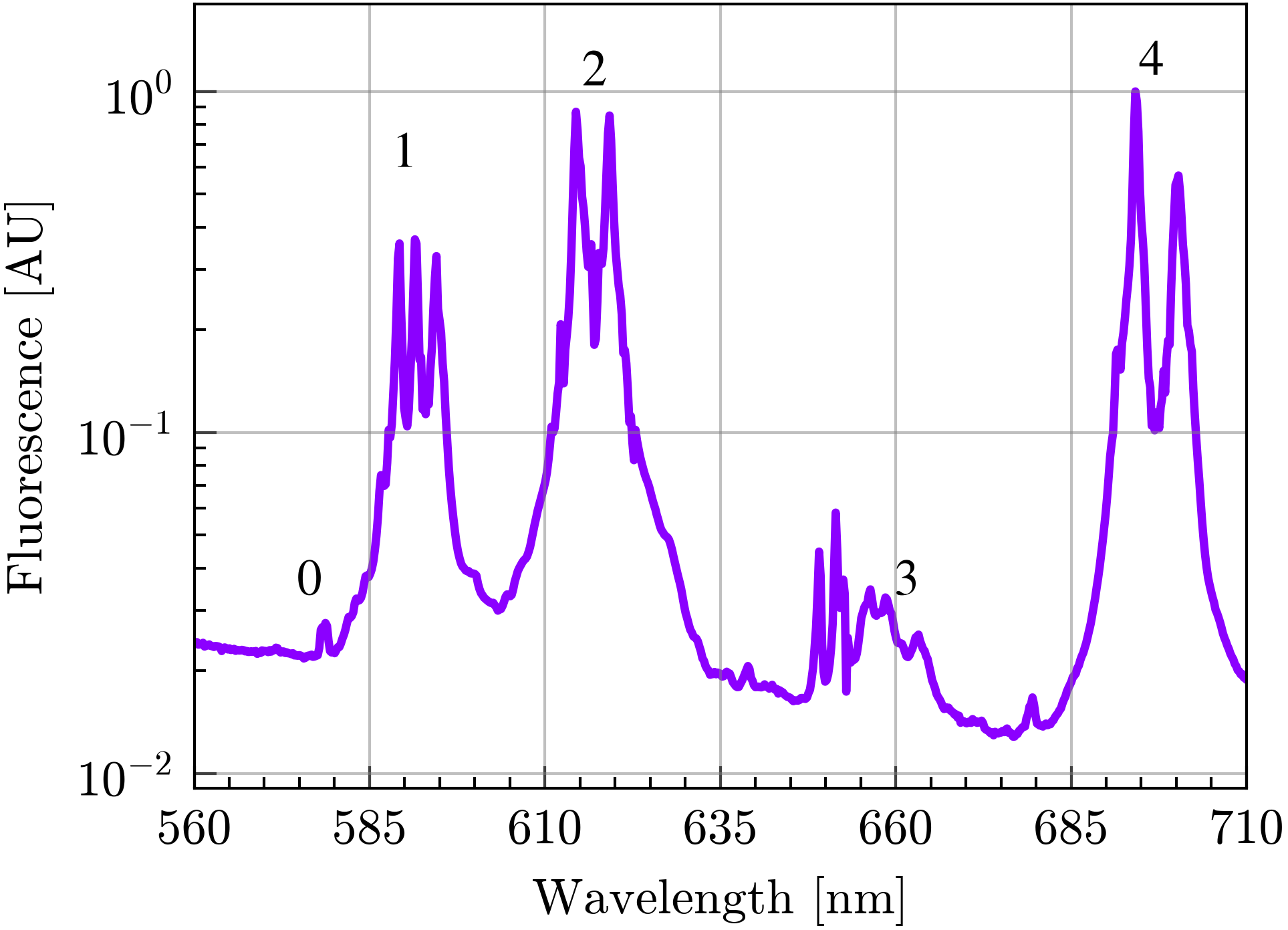}
    \caption{UV-excited emission spectroscopy of room-temperature \EuropiumThreePlus:\Anhydrite.  The transitions are labeled with $J$ as shorthand for \SevenFJtoFiveDZeroTransition{J}.}
    \label{fig:uv_excitation_spec}
\end{figure}

We investigated the strength of the \SevenFJtoFiveDZeroTransition{0} transition in \EuropiumThreePlus:\Anhydrite\ by illuminating the crystal with a \qty{375}{\nano\meter} LED and recording fluorescence with a spectrometer, see Fig.~\ref{fig:uv_excitation_spec}.  The \SevenFJtoFiveDZeroTransition{0} transition strength in \Anhydrite\ can be compared to other host crystals by normalizing to the relatively host-insensitive \SevenFJtoFiveDZeroTransition{1} magnetic-dipole transition \cite{Binnemans2015}.  The transition dipole goes as the square root of the fluorescence ratio and is a factor of \WNSMRatio\ smaller in \Anhydrite\ than in \YSO.

\begin{figure}
    \centering
    \includegraphics[width=1\linewidth]{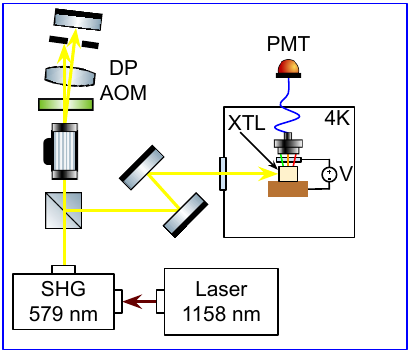}
    \caption{Light at \qty{1158}{\nano\meter} was frequency doubled and then scanned with a DP AOM.  The sample (XTL) was attached with a thermally conductive, low-outgassing epoxy (Master Bond EP37-3FLFAO) to an electrically grounded copper mount, which was in thermal contact with the cold finger of a liquid-helium cryostat.  Fluorescence was collected by an in-cryostat fiber coupler into a multi-mode fiber.  The fiber was routed through a vacuum feedthrough to a PMT.  Voltages (V) were applied to an indium-tin-oxide-coated glass slide held between the sample and the coupler.}
    \label{fig:optical_setup}
\end{figure}

\begin{figure}
    \centering
    \includegraphics[width=1\linewidth]{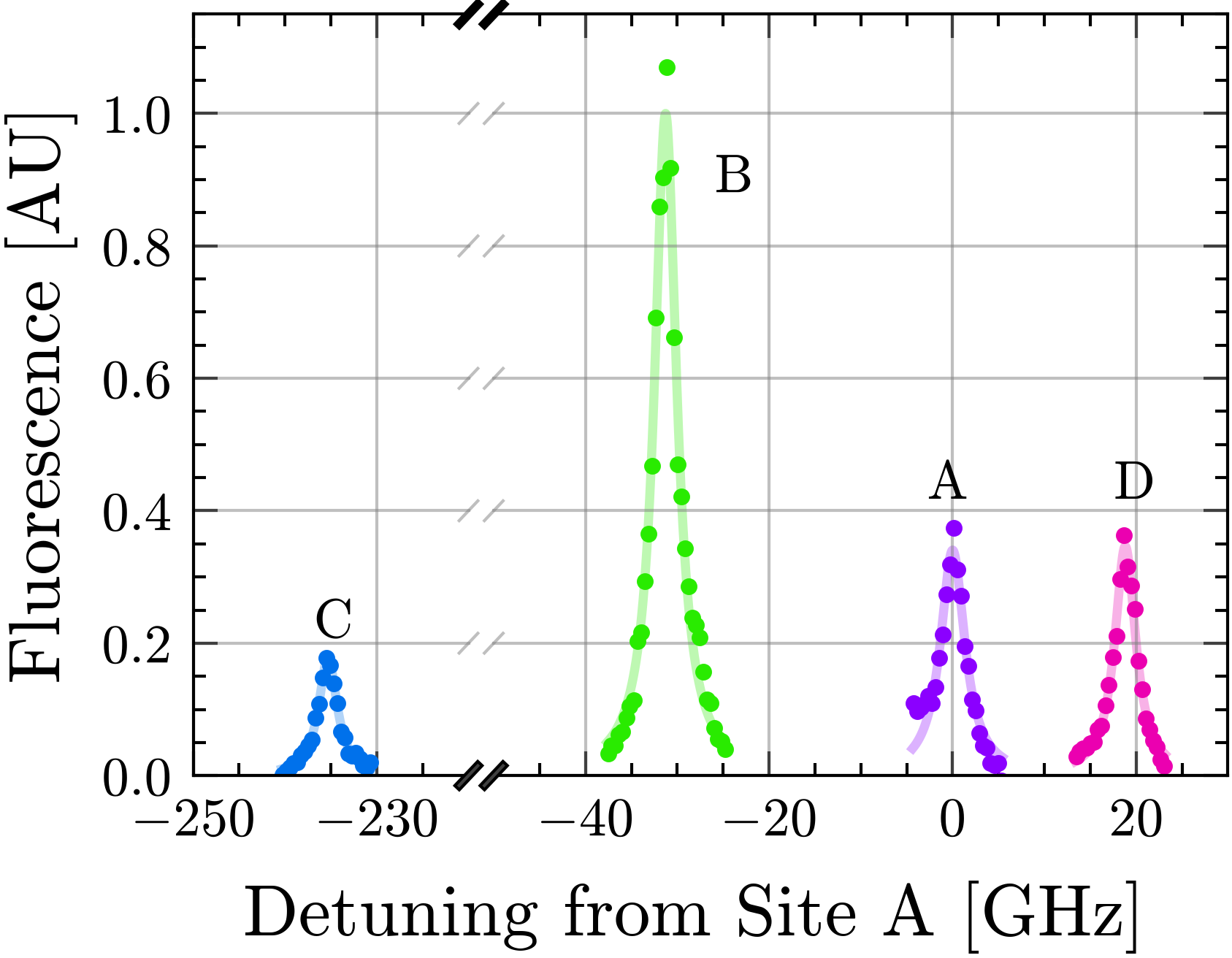}
    \caption{Excitation of the \SevenFJtoFiveDZeroTransition{0}\ transition yielded four lines, labeled Sites A, B, C, and D.  Frequencies are relative to Site A, centered at \SiteACenter.  Each line was fit to a Lorentzian to extract the center frequencies and inhomogeneous linewidths, shown in Table~\ref{tab:summary_table_inhomo_only_cold}.}
    \label{fig:fluorescence_spec}
\end{figure}

Spectroscopy of the \SevenFJtoFiveDZeroTransition{0} transition was done with \EuropiumThreePlus:\Anhydrite\ crystals at \SevenFZerotoFiveDZeroSpectroscopyTemperature, see Fig.~\ref{fig:optical_setup}.  Fluorescence was detected with a photomultiplier tube (PMT) outside the cryostat with a \qty{590}{\nano\meter} long-pass filter to reject scattered laser light and accept the \SevenFJtoFiveDZeroTransition{J\neq 0}\ fluorescence.  A \qty{50}{\micro\watt}, \qty{0.8}{\milli\meter} diameter beam was used for excitation.  The laser was scanned over four distinct \SevenFJtoFiveDZeroTransition{0} lines, see Fig.~\ref{fig:fluorescence_spec}, while its frequency was recorded on a wavemeter (MOGLabs FZW600) that was calibrated using the \EuropiumThreePlus:\YSO\ Site 2 \SevenFJtoFiveDZeroTransition{0} transition at \qty{516.6956}{\tera\hertz} \cite{Thorpe2011}.

The lines arise from different local crystal-field environments due to different charge compensation mechanisms \cite{Otsuka2020}.  Previously, from the reduced intensity of Sites A and B and the increased intensity of Site C in $\mathrm{Na^+}$-codoped crystals, Sites A and B were assigned to a \CalciumTwoPlus\ vacancy and Site C to a $\mathrm{Na^+}$ substitution, both at the nearest-neighbor calcium site \cite{Danby1984}.  These charge compensation mechanisms lower the point symmetry of Sites A, B, and C from $C_{2v}$ to $C_s$.  Site D was associated with no local charge compensation, maintaining $C_{2v}$ symmetry, and yet no \SevenFJtoFiveDZeroTransition{0} transition was previously observed \cite{Danby1984}.  As expected for a $C_{2v}$ symmetry environment, we did observe a line for Site D, detuned \SiteDDetuning\ from Site A.  The frequency separations between Sites A, B, and C agree with Danby and Manson \cite{Danby1984}.  However, our line centers are all \DanbyOffset\ higher than their measurements, which were reported with an uncertainty of \DanbyAccuracy\ \cite{Danby1984}.

\begin{figure}
    \centering
    \includegraphics[width=1\linewidth]{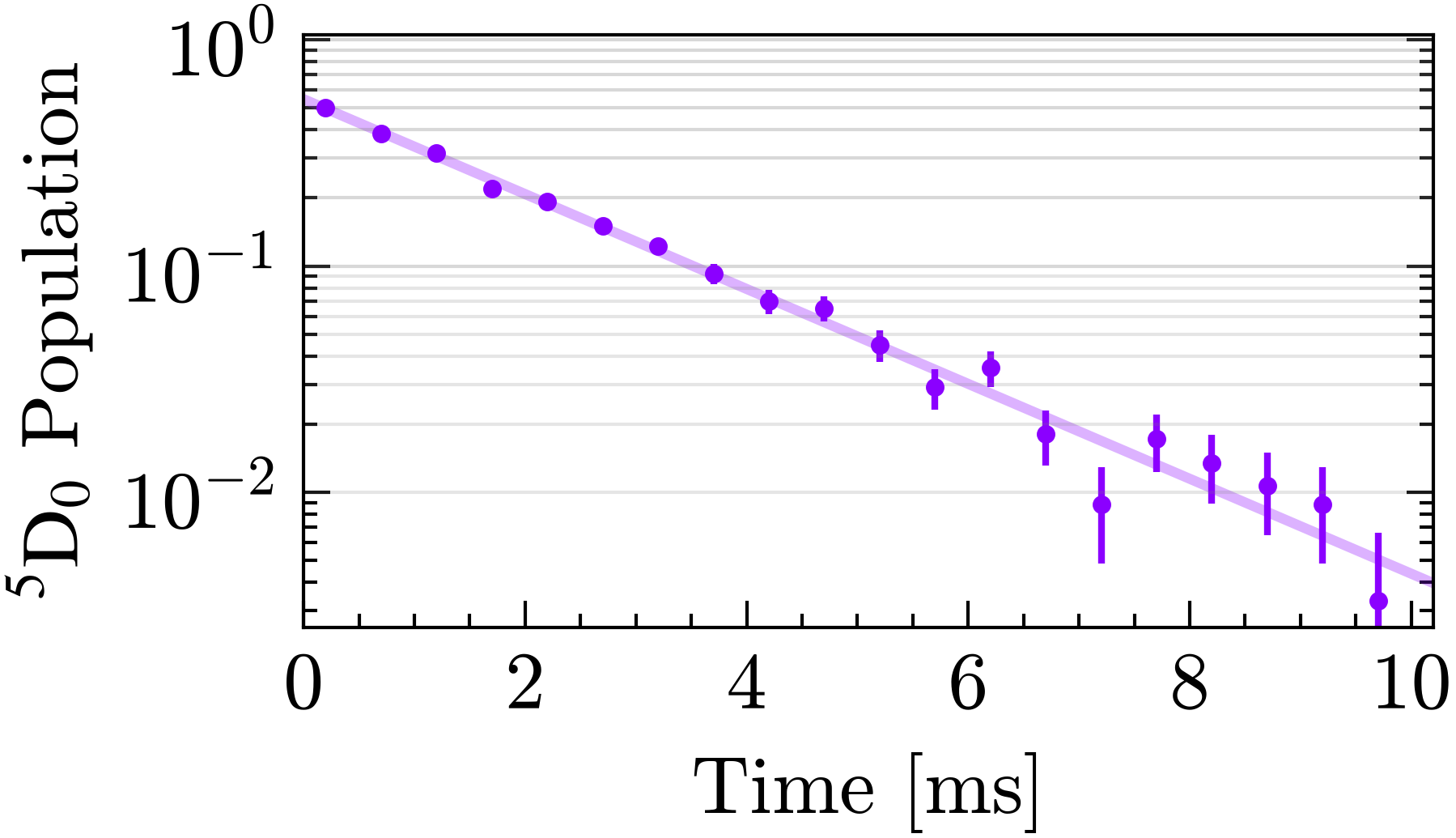}
    \caption{Lifetime of the \FiveDZero\ state in Site A of \EuropiumThreePlus:\Anhydrite.  The solid line is an exponential fit that yields a lifetime $\tau_\mathrm{1,opt}=\SiteALifetime$.}
    \label{fig:siteA_decay}
\end{figure}

We measured the \FiveDZero\ electronic state lifetime of each site by locking the laser to a given site's center frequency, saturating the transition with \qty{1}{\second} of excitation at \qty{200}{\micro\watt}, then shuttering the laser with a double-pass (DP) acousto-optic modulator (AOM) and recording the fluorescence, as shown in Fig.~\ref{fig:siteA_decay}.  The \FiveDZero\ lifetimes and the \SevenFJtoFiveDZeroTransition{0}\ centers and inhomogeneous linewidths of each site are summarized in Table~\ref{tab:summary_table_inhomo_only_cold}.

\begin{table*}
\centering 
\caption{\SevenFJtoFiveDZeroTransition{0} point groups, line centers, $f_0$, inhomogeneous linewidths, \InhomogeneousLinewidth, and relative peak intensities, $I$, as well as \FiveDZero\ lifetimes, $\tau_{1,\mathrm{opt}}$, all measured at \SevenFZerotoFiveDZeroSpectroscopyTemperature.  $I$ is normalized to Site B.}
\label{tab:summary_table_inhomo_only_cold}
{\setlength{\tabcolsep}{4pt}
\begin{tabular}{lccccc} 
\toprule
Site & Point Group & $f_0$ [GHz] & \InhomogeneousLinewidth\ [GHz] & $I$ & $\tau_{1,\mathrm{opt}}$ [ms] \\ 
\midrule
A & $C_s$ & \SiteACenterNoUnit & \SiteAWidthNoUnit & \SiteAIntensity & \SiteALifetimeNoUnit \\ 
B & $C_s$ & \SiteBCenterNoUnit & \SiteBWidthNoUnit & \SiteBIntensity & \SiteBLifetimeNoUnit \\ 
C & $C_s$ & \SiteCCenterNoUnit & \SiteCWidthNoUnit & \SiteCIntensity & \SiteCLifetimeNoUnit \\ 
D & $C_{2v}$ & \SiteDCenterNoUnit & \SiteDWidthNoUnit & \SiteDIntensity & \SiteDLifetimeNoUnit \\ 
\bottomrule
\end{tabular}
}
\end{table*}

\section{Spectral Hole Burning}
The nuclear electric quadrupole moments, $Q$, of \EuropiumOneFiveOne\ and \EuropiumOneFiveThree, both with $I=5/2$, interact with the electric field gradients of the crystal, giving rise to the Hamiltonian
\begin{equation}
    H_Q = C_Q\{I_z^2-\frac{I^2}{3}+\frac{\eta}{3}(I_x^2-I_y^2)\},
    \label{eqn:quadrupole_hamiltonian}
\end{equation}
where \[C_Q=\frac{3eQV_{zz}}{4I(2I-1)h}\] is the quadrupole hyperfine constant, and \[\eta=\frac{V_{xx}-V_{yy}}{V_{zz}}\] is the electric field gradient asymmetry parameter.  This interaction separates the six nuclear spin sublevels into three sets of Kramers-degenerate pairs.  The separations between these levels are greater than the homogeneous linewidth of the \SevenFJtoFiveDZeroTransition{0} transition at \SevenFZerotoFiveDZeroSpectroscopyTemperature.  However, the separations are still typically smaller than the optical inhomogeneous linewidth (\InhomogeneousLinewidth), so optical pumping occurs as holes are depleted and antiholes are populated within the single inhomogeneous line (known as spectral hole burning), rather than between fully optically resolved states \cite{Moerner1988}.

\begin{figure}
    \centering
    \includegraphics[width=1\linewidth]{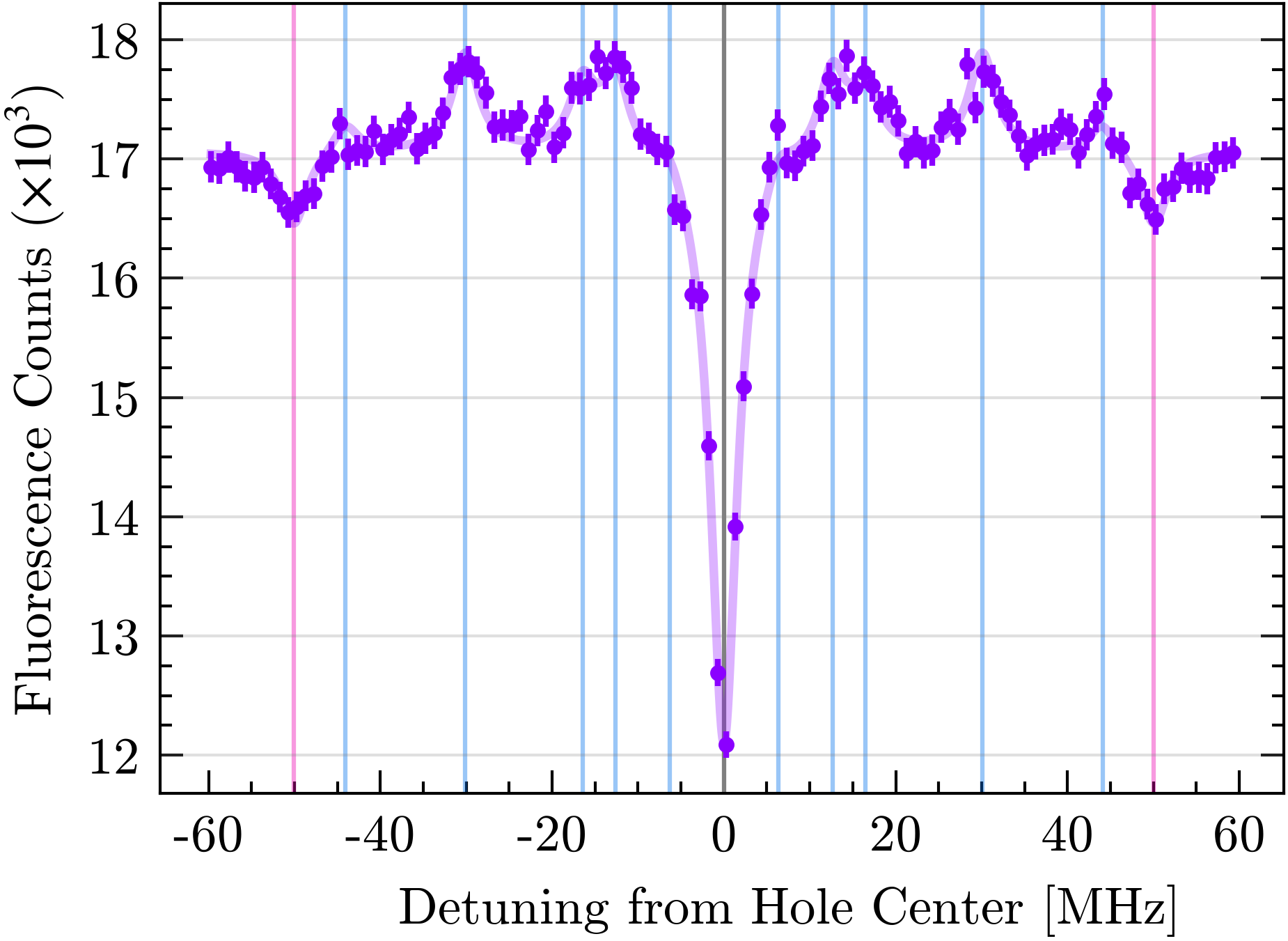}
    \caption{A \SiteAHoleWidth-wide spectral hole is burned within the Site A inhomogeneous line.  Side holes (pink) and antiholes (blue) are highlighted with vertical lines.  Holes and antiholes were fit to Lorentzians.}
    \label{fig:hole_burn}
\end{figure}

Although Site B has the greatest intensity, the Site A hyperfine interaction is nearly axial ($\eta\approx0$) making its hole-burning spectrum easier to interpret \cite{Silversmith1984}.  Thus, we focused on hole-burning spectroscopy for Site A.  We used an in-cryostat fiber coupler to collect fluorescence, see Fig.~\ref{fig:optical_setup}.  The laser frequency was stabilized to an optical cavity using a Pound--Drever--Hall lock and scanned with a double-pass AOM.  Holes were burned with an \HoleBurnPower, \HoleBurnTime\ single-frequency pulse and then probed with an \HoleBurnScanPower, \HoleBurnScanRate\ scan over $\pm$\qty{60}{\mega\hertz} relative to the burn frequency, see Fig.~\ref{fig:hole_burn}.

\begin{figure}
    \centering
    \includegraphics[width=1\linewidth]{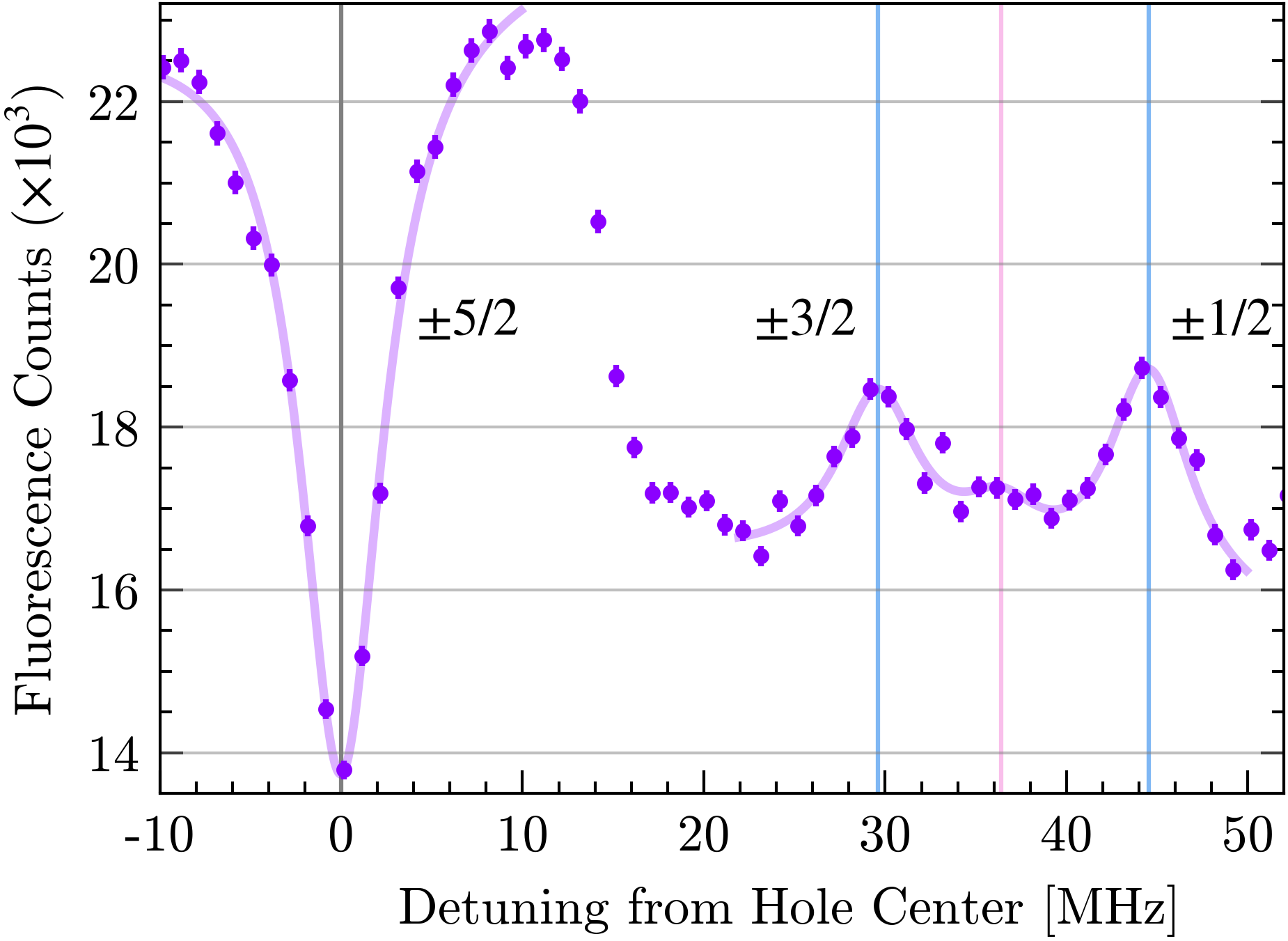}
    \caption{An \HoleBurnPower\ laser pulse burns a hole (gray line) and produces two strong \EuropiumOneFiveThree\ antiholes (blue lines) within the depleted region from \num{15} to \qty{50}{\mega\hertz}.  The hole and antiholes are assigned to the \EuropiumOneFiveThree\ $\ket{\pm m_I}$ Kramers doublets.  A weaker \EuropiumOneFiveOne\ antihole persists between them (pink line).  The quantization axis is set by the principal axis of the electric field gradient tensor, whose orientation relative to the crystal axes remains to be determined.}
    \label{fig:antiholes}
\end{figure}

The \EuropiumOneFiveOne\ and \EuropiumOneFiveThree\ antihole patterns overlap, complicating the assignment of antiholes to isotopes.  \EuropiumOneFiveThree\ features were isolated by depleting the region between \num{15} and \qty{50}{\mega\hertz} detuned from the main burn with a high-power sweep.  Repeating the depletion and burn pulses created a closed optical cycle for \EuropiumOneFiveThree, leaving only two strong \EuropiumOneFiveThree\ antiholes and a weaker \EuropiumOneFiveOne\ antihole within the depletion region.  The \EuropiumOneFiveOne\ antihole is weaker as it is associated with a side hole rather than the main hole, requiring additional pumping steps and representing a smaller subset of ions because it depends on the \FiveDZero\ hyperfine splittings.  The simplicity of this spectrum compared to the single-burn spectra seen in Fig.~\ref{fig:hole_burn} made it easier to assign features to isotopes, see Fig.~\ref{fig:antiholes}, and allowed the determination of the sign (and not just the magnitude) of the hyperfine constant.  The \EuropiumOneFiveThree\ antiholes are detuned by \AntiholeOneDetuning\ and \AntiholeTwoDetuning\ from the main hole, corresponding to the frequency differences between $\pm 5/2$ - $\pm 3/2$ and $\pm 5/2$ - $\pm 1/2$, respectively.  These splittings agree with previous NMR measurements of the hyperfine structure \cite{Silversmith1984,Silversmith1985}.  Fitting the two \EuropiumOneFiveThree\ hyperfine splittings to the Hamiltonian in Eq.~\eqref{eqn:quadrupole_hamiltonian} yields $C_Q = \SiteAP$ and $\eta = \SiteAEta$.

\begin{figure}
    \centering
    \includegraphics[width=1\linewidth]{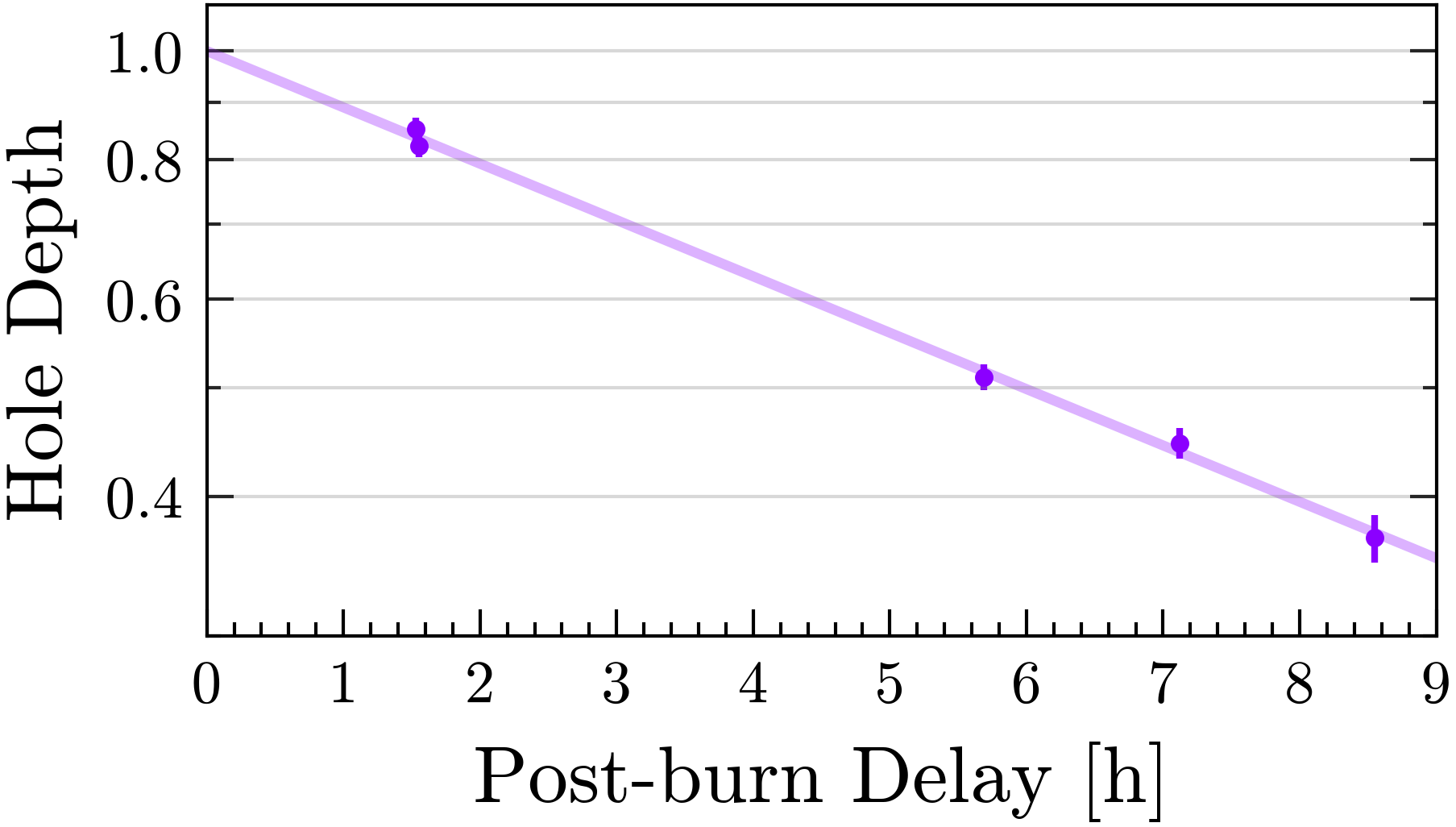}
    \caption{Lifetime of spectral holes in Site A of \EuropiumThreePlus:\Anhydrite.  Data points are measured hole depths and the solid line is an exponential fit that yields a lifetime $\tau_\mathrm{1,nuc}=\SiteAHoleLifetime$.}
    \label{fig:hole_lifetime_old}
\end{figure}

We measured the nuclear spin relaxation for Site A by burning holes and waiting for a variable delay before measuring their depths.  The nuclear $T_1$ at \SevenFZerotoFiveDZeroSpectroscopyTemperature\ is \SiteAHoleLifetime, see Fig.~\ref{fig:hole_lifetime_old}.

\section{The Anisotropic Linear Stark Shift}
\begin{figure*}
    \centering
    \includegraphics[width=1\linewidth]{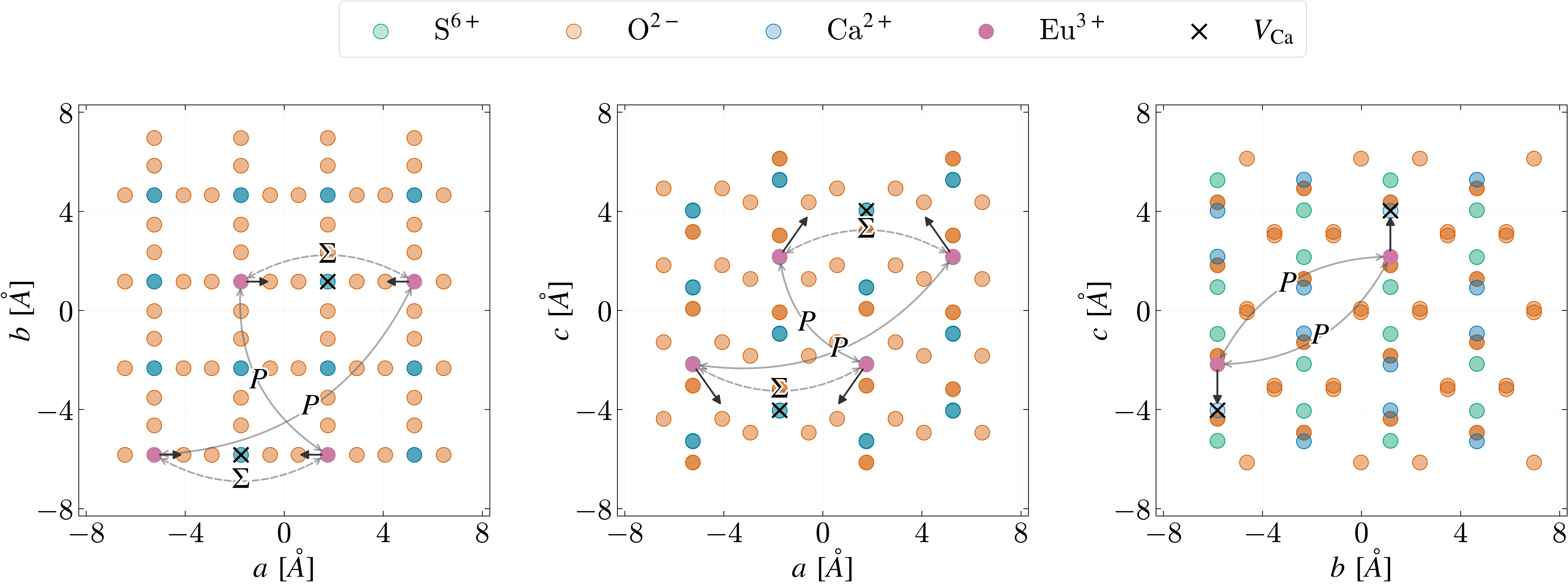}
    \caption{Crystal structure of Site A \EuropiumThreePlus\ in \Anhydrite\ viewed normal to the three orthogonal crystal axes \cite{Anhydrite2020, Horton2025, Nima2025}.  Each \EuropiumThreePlus\ ion is plotted with the direction of the crystal-field-induced electric dipole moment (dark gray arrow).  Pairs of $P$- and $bc$-mirror-plane $\Sigma$-related orientations are linked by lighter solid and dashed arrows, respectively.}
    \label{fig:comagnetometers}
\end{figure*}

The \SevenFJtoFiveDZeroTransition{0} transition is allowed only in sites with polar symmetry, such as $C_s$ and $C_{2v}$ \cite{Binnemans2015}.  In these low-symmetry sites, \EuropiumThreePlus\ ions are electrically polarized.  Therefore, the difference $\vec{d}=\vec{d}_\mathrm{e}-\vec{d}_\mathrm{g}$ between the electric dipole moments of the ground \SevenFZero\ state and the excited \FiveDZero\ state leads to a linear Stark shift of the optical transition under the application of a lab electric field.  Since Site A has $C_s$ symmetry (two symmetry operations) within a crystal with point group $D_{2h}$ (eight symmetry operations) \cite{Hawthorne1975}, it has four (eight over two) symmetry-related orientations of $\vec{d}$ \cite{Graf1997}.  These orientations consist of two pairs related by parity, $P$, with eigenvalues $\rho=\pm1$.  The $ac$-plane is the $C_s$ mirror plane \cite{Danby1984}, constraining all orientations to lie within it.  Because the crystal's point group contains a $bc$-mirror symmetry, the orientations are mirror-symmetric under reflections across the $bc$-plane, $\Sigma$, with eigenvalues $\sigma=\pm1$.  Thus each orientation of $\vec{d}$ makes an angle $\theta$ with the $c$-axis.  This produces four classes of ions, see Fig.~\ref{fig:comagnetometers}, with $\vec{d}(\sigma,\rho)=d\rho[\cos(\theta)\hat{c}+\sigma\sin(\theta)\hat{a}]$, where $d$ is the dipole's magnitude and $\hat{a}$($\hat{c}$) are unit vectors along the $a$($c$)-axis of the crystal.  An applied electric field $\ELab$ interacts with the dipole moment, causing a \SevenFJtoFiveDZeroTransition{0} linear Stark shift
\begin{equation}
    \delta f=-\frac{d}{h}\rho[\ELab\cdot\hat{c}\ \cos(\theta)+\sigma \ELab\cdot\hat{a}\ \sin(\theta)].
    \label{eqn:stark_shift}
\end{equation}
Fields applied along the $a$- and $c$-axes will split the $\Sigma$- and $P$-related orientations, respectively, whereas fields along the $b$-axis will not cause linear shifts.

\begin{figure*}
    \centering
    \adjustbox{valign=b}{\begin{subfigure}[b]{0.47\textwidth}
        \centering
        \includegraphics[width=\textwidth]{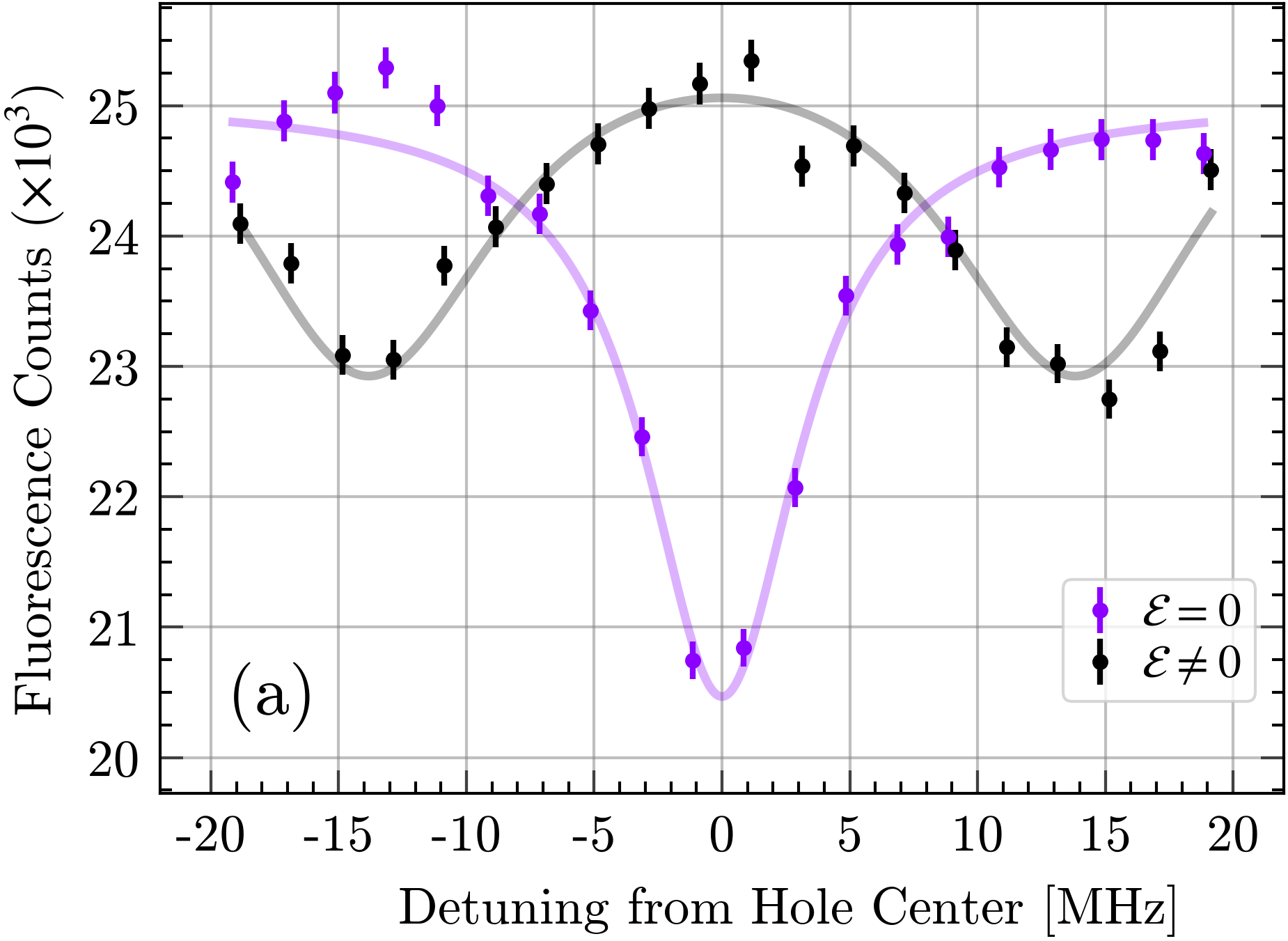}
        \phantomcaption
        \label{fig:split_hole}
    \end{subfigure}}
    \hspace{0.02\textwidth}
    \adjustbox{valign=b}{\begin{subfigure}[b]{0.47\textwidth}
        \centering
        \includegraphics[width=\textwidth]{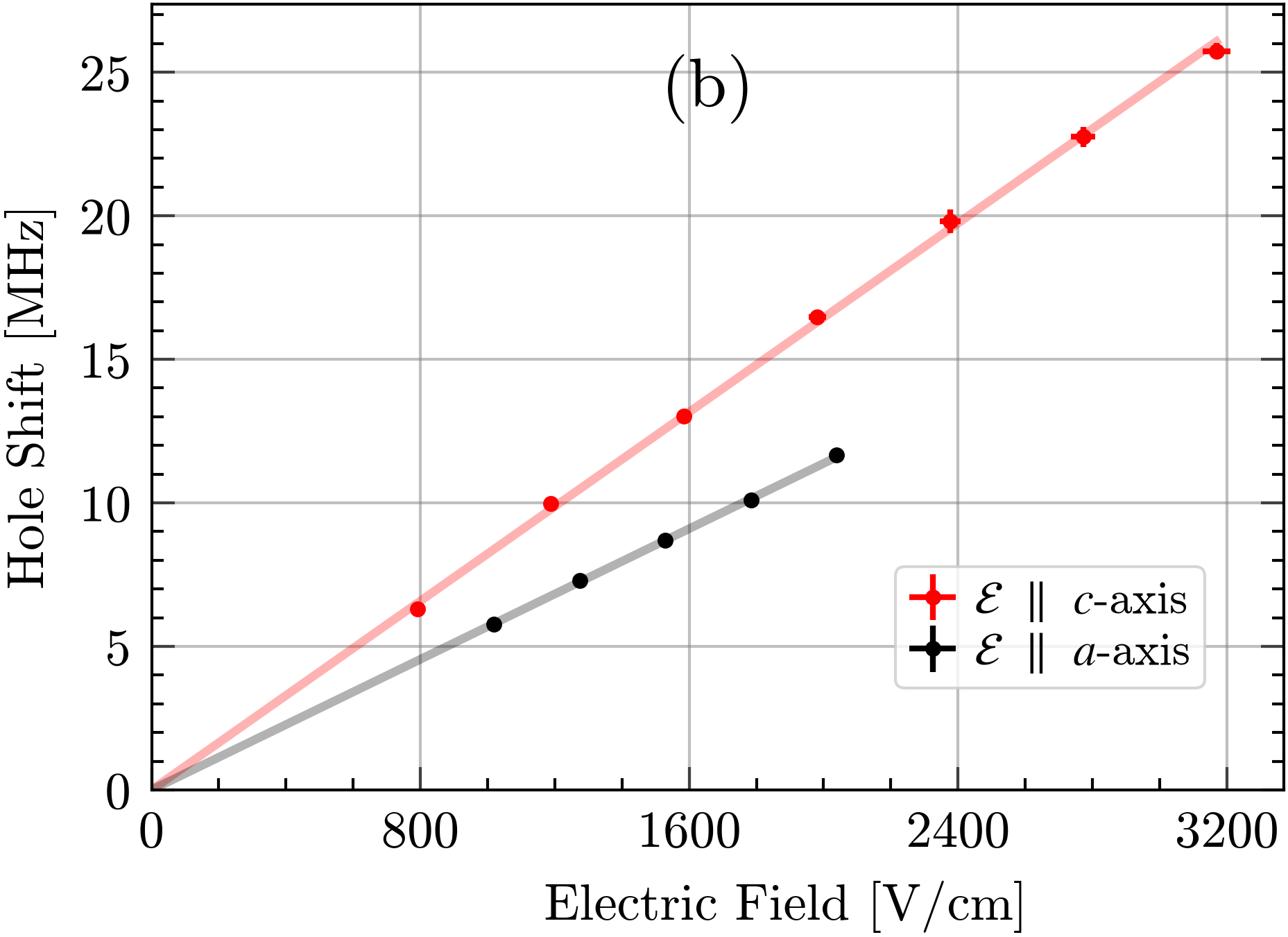}
        \phantomcaption
        \label{fig:stark_splitting}
    \end{subfigure}}
    \caption{
        (a) A \cAxisSplitHoleField\ field along the crystal $c$-axis splits a single spectral hole (purple) in two (black), separated by \cAxisSplitHoleSplitting.
        (b) Varying the applied field linearly shifts the hole positions.  The larger shift for fields applied along the $c$-axis suggests the induced dipole lies primarily along the $c$-axis.
    }
    \label{fig:stark_combined}
\end{figure*}

We measured the linear Stark shift by burning a spectral hole with a high-power laser pulse, then scanning with low power across the hole while applying an electric field.  The field was generated by applying a voltage to the indium-tin-oxide-coated glass slide, see Fig.~\ref{fig:optical_setup}, and calculated using the dielectric tensor of \Anhydrite\ \cite{Iishi1979}.  The crystal was oriented such that the applied field aligned with the $a$-, $b$-, or $c$-axis to better than \AlignmentUncertainty.  A linear fit of the hole shift (half the splitting between the two holes) versus the electric field applied along the crystal $a$- and $c$-axes gave linear Stark coefficients of \aAxisStarkSplittingConstant\ and \cAxisStarkSplittingConstant, respectively, see Fig.~\ref{fig:stark_combined}.  The ratio of the two coefficients gives an angle of \DAngleFromCAxis\ between the induced dipoles and the crystal $c$-axis, within \DAngleSigma\ $\sigma$ of the \ElectrostaticEFieldAngle\ predicted by a point charge model of one \EuropiumThreePlus\ substitution paired with a neighboring calcium vacancy and without lattice deformation \cite{Anhydrite2020, Horton2025}.  The charge compensation mechanisms for Sites A and B were not previously distinguished by experiment \cite{Otsuka2020}.  Our measurement of the induced dipole orientation favors Site A being one \EuropiumThreePlus\ substitution paired with a \CalciumTwoPlus\ vacancy, and Site B being two \EuropiumThreePlus\ substitutions paired with one \CalciumTwoPlus\ vacancy.  No splitting was observed for fields along the $b$-axis, confirming the $C_s$ point symmetry of Site A.

\section{Conclusion}

We have grown bulk single crystals of \EuropiumThreePlus:\Anhydrite\ using solution growth.  We observed four \SevenFJtoFiveDZeroTransition{0} lines, which we attribute to the four non-equivalent \EuropiumThreePlus\ sites.  Three of our lines are offset by \DanbyOffset\ from prior measurements, and the fourth has no counterpart \cite{Danby1984}.  For the nearly axial Site A, we demonstrated optical state preparation of the nuclear spin populations in \EuropiumThreePlus:\Anhydrite, enabling measurement of the \SevenFZero\ hyperfine structure.  Finally, we measured the linear Stark shift of the \SevenFJtoFiveDZeroTransition{0}\ optical transition for electric fields along the $a$- and $c$-axes.  The observation of $a$- and $c$-axis Stark shift coefficients and the null result for fields along the $b$-axis confirm the assignment of $C_s$ point symmetry and determine the orientations of the crystal-field-induced electric dipole moments.  The linear Stark shift distinguishes ion pairs that are related by parity, which is a critical ingredient for comagnetometry \cite{Royce1963, Nima2025, Nima2026}.  More generally, this shift is a powerful tool for spectral tailoring of the optical transition, which may be used to control long-lived nuclear spin states.  The spectroscopy of Eu-doped \Anhydrite\ demonstrated here creates new possibilities for precision measurements of $T$-violation and wavelike dark matter, along similar lines as recent experiments with Eu-doped \YSO\ \cite{Fan2026, Nima2026}.  Observation of long nuclear spin coherence times in \Anhydrite\ will enable measurements with correspondingly improved precision and greater high-energy reach.

\begin{acknowledgments}

We acknowledge helpful discussions with Bassam Nima and Mingyu Fan.  This project was supported by the Alfred P. Sloan Foundation grant No. G-2023-21045 and the John Templeton Foundation grant No. 63119 through the Small-Scale Experiments for Fundamental Physics program, the Gordon and Betty Moore Foundation grant DOI:10.37807/GBMF12970, the Eddleman Center for Quantum Innovation, F. I. H. and S. S. acknowledge support from the National Science Foundation (NSF) NRT award No. 2152201, and A. M. J. acknowledges support from NSF award No. 2146555.
\end{acknowledgments}

\FloatBarrier

\bibliography{references}
\end{document}